\documentclass[10pt,a4paper,twocolumn]{article}

\usepackage[T1]{fontenc}
\usepackage[utf8]{inputenc}
\usepackage{lmodern}
\usepackage[english]{babel}
\usepackage[a4paper,margin=18mm,columnsep=6mm]{geometry}
\usepackage{microtype}
\usepackage{graphicx}
\usepackage{booktabs}
\usepackage{tabularx}
\usepackage{array}
\usepackage{listings}
\usepackage[font=small,labelfont=bf,labelsep=period]{caption}
\usepackage[compact]{titlesec}
\usepackage{enumitem}
\usepackage{url}

\usepackage[hidelinks,pdftitle={Implementing AUTOSAR OS Schedule Tables in an OSEK-Compatible Real-Time Operating System},pdfauthor={Apostolos Georgiadis}]{hyperref}
\usepackage{orcidlink}

\newcommand{\code}[1]{\texttt{#1}}
\newcolumntype{L}{>{\raggedright\arraybackslash}X}
\setlist{itemsep=1pt,topsep=3pt}

\title{Implementing AUTOSAR OS Schedule Tables in an\\OSEK-Compatible Real-Time Operating System}
\author{Apostolos Georgiadis\,\orcidlink{0009-0002-4729-4010}\\[3pt]
  {\normalsize Esslingen am Neckar, Germany}}
\date{\small Technical report, December 2026\\Based on the author's bachelor thesis at Hochschule Esslingen, University of Applied Sciences (2010)}

\begin{document}
\twocolumn[
\begin{@twocolumnfalse}
\maketitle
\begin{center}\begin{minipage}{0.86\textwidth}
\begin{abstract}
\noindent OSEK/VDX OS, the operating system standard used in many automotive control units, is event-triggered. Tasks run when other tasks, interrupt routines or alarms activate them. Periodic and time-triggered task sequences have to be built from alarms and counters, which becomes hard to follow as the number of alarms grows. AUTOSAR OS keeps the OSEK programming model and adds Schedule Tables: statically configured timetables that activate tasks and set events at fixed offsets on a counter, and that can be synchronised to a global time base. The goal of this report is to show how Schedule Tables bring time-triggered activation into an event-triggered OSEK kernel, and what an implementation has to take care of. The report describes the semantics of AUTOSAR OS Schedule Tables and their integration into DOSEK, an OSEK-compatible real-time operating system developed for teaching at Hochschule Esslingen, University of Applied Sciences. The implementation adds Schedule Tables and the AUTOSAR counter interface to the event-triggered kernel while keeping its priority-based scheduling. It also introduces a static configuration scheme and an AUTOSAR-conformant file structure. Test applications on a Freescale HCS12 microcontroller showed the expected behaviour for starting, stopping and chaining tables. The work was carried out in 2010 as a bachelor thesis and is presented here in condensed form, with a short retrospective.

\end{abstract}
\end{minipage}\end{center}
\vspace{1.2em}
\end{@twocolumnfalse}
]

\section{Introduction}

Automotive control units run real-time operating systems that must react within bounded time. Vehicle manufacturers and suppliers standardised such an operating system in the OSEK/VDX project~\cite{osekos}. OSEK/VDX OS is static, which means that all operating system objects are defined at build time. It is also event-triggered in the sense of~\cite{kopetz}. A task becomes ready when another task, an interrupt service routine or an alarm activates it, and a priority-based scheduler decides which ready task runs.

Many control functions are periodic, however, and distributed functions such as brake-by-wire need tasks that run at defined points in time, often aligned across several control units. OSEK/VDX addressed this with a separate, strictly time-triggered operating system, OSEKtime~\cite{osektime}. Within an OSEK OS system, time-triggered behaviour has to be assembled from alarms and counters, which becomes difficult to follow when many alarms are involved.

AUTOSAR OS~\cite{autosaros} builds on OSEK OS and adds Schedule Tables. A Schedule Table is a statically configured timetable that, driven by a counter, activates tasks and sets events at fixed offsets. Tables can repeat, can be chained and can be synchronised to a global time base. They bring time-triggered activation into an event-triggered, priority-scheduled kernel without replacing it. The goal here is to show how Schedule Tables can be added to such a kernel and what an implementation has to take care of.

This report describes the implementation of Schedule Tables in DOSEK (Didactic OSEK), an OSEK-compatible real-time operating system developed at Hochschule Esslingen, University of Applied Sciences, for teaching and for student projects such as a quadcopter~\cite{dosek}. Before this work, DOSEK was purely event-triggered. The work was carried out in 2010 as the author's bachelor thesis~\cite{thesis} and is presented here in condensed form. Its contributions are:
\begin{itemize}
  \item a compact description of Schedule Table semantics in AUTOSAR OS, including starting, chaining and both forms of synchronisation,
  \item a design that adds Schedule Tables and the AUTOSAR counter interface to an event-triggered OSEK kernel while keeping its priority-based scheduling,
  \item a static configuration scheme and an AUTOSAR-conformant file structure that separates hardware-specific from hardware-independent code,
  \item validation with test applications on a Freescale HCS12 microcontroller.
\end{itemize}

Section~\ref{sec:background} summarises OSEK OS, OSEKtime and AUTOSAR OS and discusses related work. Section~\ref{sec:st} describes Schedule Tables. Section~\ref{sec:design} presents the design in DOSEK and Section~\ref{sec:validation} its validation. Section~\ref{sec:discussion} discusses the results and their limits, looks at Schedule Tables in the current AUTOSAR release and collects next steps and further ideas. Section~\ref{sec:conclusion} concludes.

\section{Background}\label{sec:background}

\subsection{OSEK/VDX OS}

OSEK/VDX OS~\cite{osekos} targets control units with a single processor core. Tasks, events, resources, alarms and counters are configured statically, typically in the OSEK Implementation Language (OIL)~\cite{oil}, so no objects are created or released at run time.

Basic tasks run to completion without blocking and move between the states \emph{suspended}, \emph{ready} and \emph{running}. Extended tasks can also wait for events, which adds the state \emph{waiting}. Each task has a static priority. Ready tasks are kept in one FIFO queue per priority, and the scheduler selects the first task of the highest non-empty queue. A task is either fully preemptive, in which case a higher-priority task takes the processor as soon as it becomes ready, or non-preemptive, in which case rescheduling only happens when the running task terminates, waits for an event or calls \code{Schedule()}.

Timing in OSEK OS rests on counters and alarms. A counter is incremented, for example from a timer interrupt. An alarm attached to it activates a task, sets an event or calls a callback when the counter reaches a given value, once or cyclically.

\subsection{OSEKtime}

OSEKtime~\cite{osektime} is a strictly time-triggered operating system for safety-relevant distributed functions such as brake-by-wire. A static dispatcher table defines when each task starts and by when it must finish. Tasks have no priorities, and the communication layer FTCom~\cite{ftcom} keeps the clocks of the nodes in step with a global time. An event-triggered OSEK OS can run in the idle time of OSEKtime. AUTOSAR OS adopts the idea of statically planned activation times. Table~\ref{tab:compare} compares the three operating systems.

\begin{table*}[t]
\centering
\caption{OSEK OS~\cite{osekos}, OSEKtime~\cite{osektime} and AUTOSAR OS~\cite{autosaros} compared.}
\label{tab:compare}
\small
\begin{tabularx}{\textwidth}{@{}>{\raggedright\arraybackslash}p{0.17\textwidth}LLL@{}}
\toprule
 & OSEK OS & OSEKtime & AUTOSAR OS \\
\midrule
Architecture & static, event-triggered & static, time-triggered & static, event-triggered with time-triggered activation \\
Typical use & body and powertrain functions & X-by-wire, safety-relevant functions & all of these, scaled by class \\
Task model & basic and extended tasks & time-triggered tasks & basic and extended tasks \\
Priorities & yes & no & yes \\
Scheduling & dynamic, by priority & static dispatcher table & dynamic, by priority, activation times from Schedule Tables \\
Preemption & full or none, per task & preemptive & full or none, per task \\
Global time & no & yes, via FTCom & optional, via Schedule Table synchronisation \\
\bottomrule
\end{tabularx}
\end{table*}

\subsection{AUTOSAR OS}

AUTOSAR defines a layered software architecture for control units, with application software components at the top, a runtime environment (RTE) in the middle and basic software below~\cite{kindel}. The operating system belongs to the services layer of the basic software. AUTOSAR OS~\cite{autosaros} is backward compatible with OSEK OS and reuses most of its interface and semantics. It adds concepts that are functionally similar to those of OSEKtime, such as statically defined activation times and synchronisation to a global time, but realises them with its own interface on top of the priority-based scheduler. Further additions include stack monitoring, memory protection and timing protection. These features are grouped into four scalability classes (Table~\ref{tab:sc}). Schedule Tables and the counter interface are part of all four. From AUTOSAR 3.0 on, the operating system is configured in XML, while earlier versions used OIL~\cite{autosaros}. This work is based on release 4.0 of the specification.

\begin{table}[tbp]
\centering
\caption{Scalability classes of AUTOSAR OS~\cite{autosaros}, features relevant to this work.}
\label{tab:sc}
\footnotesize
\begin{tabular}{@{}>{\raggedright\arraybackslash}p{0.46\columnwidth}cccc@{}}
\toprule
Feature & SC1 & SC2 & SC3 & SC4 \\
\midrule
OSEK OS compatible interface & yes & yes & yes & yes \\
Schedule Tables, counter interface & yes & yes & yes & yes \\
Stack monitoring & yes & yes & yes & yes \\
Memory and service protection & no & no & yes & yes \\
Timing protection, Schedule Table synchronisation & no & yes & no & yes \\
\bottomrule
\end{tabular}
\end{table}

\subsection{Related work}\label{sec:related}

Kopetz~\cite{kopetz} contrasts event-triggered and time-triggered systems, and the time-triggered architecture~\cite{tta} builds dependable distributed systems on a global time base and statically planned communication. OSEKtime applies this idea to automotive control units. AUTOSAR OS Schedule Tables take a middle position: activation times are planned statically, while execution stays priority-based.

AUTOSAR is developed by a partnership of more than 300 companies~\cite{autosaraoc}, and its operating system is the successor of OSEK OS in automotive control units. AUTOSAR also publishes methods for the timing analysis and design of such systems~\cite{autosartiming}, which address the question left open by priority-based execution: when an activated task actually runs.

Besides commercial products, several kernels implement the OSEK/VDX interface. Trampoline~\cite{trampoline2006} started as an open-source implementation of OSEK/VDX OS and today also follows the AUTOSAR OS interface, including Schedule Tables~\cite{trampoline}. dOSEK~\cite{dosekfau} is a research kernel from Friedrich-Alexander-Universit\"at Erlangen-N\"urnberg that hardens an OSEK kernel against transient hardware faults through static tailoring and arithmetic encoding. Despite the similar name, it is not related to the DOSEK used here. These kernels target production use or research questions. DOSEK, in contrast, was built for teaching. This report documents how such a small kernel was extended with AUTOSAR-style time-triggered activation.

\section{Schedule Tables in AUTOSAR OS}\label{sec:st}

\subsection{Structure}

\begin{figure*}[t]
\centering
\includegraphics[width=0.94\textwidth]{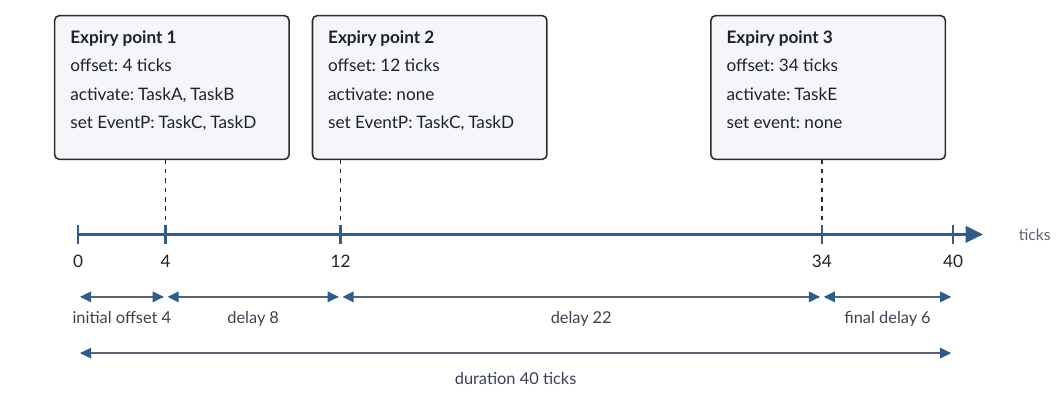}
\caption{Structure of a Schedule Table with three expiry points and a duration of 40 ticks. Offsets are counted from the start of the table (example from~\cite{thesis}).}
\label{fig:structure}
\end{figure*}

A Schedule Table is driven by exactly one counter and consists of expiry points (Figure~\ref{fig:structure}). Each expiry point has an offset in counter ticks, measured from the start of the table, and a set of actions. An action is either the activation of a task or the setting of an event. The specification~\cite{autosaros} requires at least one expiry point per table and at least one action per expiry point. Offsets must be unique. The initial offset, unless it is zero, and the delays between expiry points must lie between the minimum cycle and the maximum allowed value of the counter. The distance from the start of the table to the first expiry point is the initial offset, the distances between expiry points are delays, and the distance from the last expiry point to the end is the final delay. Together they make up the duration of the table.

An expiry point can activate a task and set an event for the same task. If the task is suspended at that moment and the event is set first, the call fails. Release 4.0 therefore requires that all task activations of an expiry point are processed before its event settings~\cite{autosaros}. A table is either single-shot, in which case it stops at the end of its duration, or repeating, in which case it starts again and executes the same actions in every period. Several tables can exist in one system.

\subsection{Starting, stopping and chaining}

\begin{figure*}[t]
\centering
\includegraphics[width=0.94\textwidth]{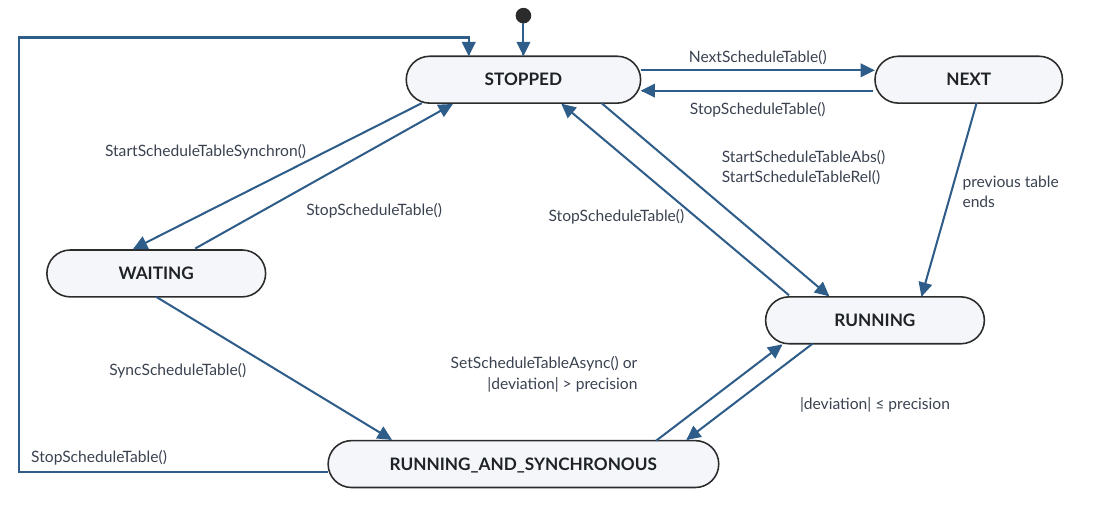}
\caption{States of an explicitly synchronised Schedule Table, after~\cite{autosaros} and~\cite{thesis}. The prefix \code{SCHEDULETABLE\_} is omitted. Tables without synchronisation only use STOPPED, NEXT and RUNNING. Implicitly synchronised tables run in RUNNING\_AND\_SYNCHRONOUS from their start.}
\label{fig:states}
\end{figure*}

A table is started either relative to the current counter value or at an absolute counter value (Table~\ref{tab:api}). With the counter at~3, a relative start with an offset of~1 and an absolute start at~4 both start the table at counter value~4. \code{StopScheduleTable()} stops a table at once. \code{NextScheduleTable(From, To)} puts a second table into the state \emph{next}, and the operating system starts it as soon as the first table reaches the end of its duration. This allows mode changes at table boundaries. Figure~\ref{fig:states} shows the states of a table and the calls that change them. Figure~\ref{fig:chaining} in Section~\ref{sec:validation} shows a chaining example.

\subsection{Synchronisation}

In a repeating table, the expiry points fall on the same counter values in every period only if the duration of the table equals the range of the counter. Processing expiry points at known counter values is called synchronisation, and AUTOSAR OS offers two forms of it.

With implicit synchronisation, the table is driven by the counter that provides the time base. This is typical for time-triggered networks such as FlexRay, where the communication hardware keeps the network time and presents it to the operating system as a timer~\cite{autosaros,zimmermann}. The duration of the table must equal the range of the counter, and the table must be started at an absolute counter value. Each expiry point is then processed at the start value plus its offset in every period. A start at counter value~0 makes the offsets equal to counter values.

\begin{figure*}[t]
\centering
\includegraphics[width=0.94\textwidth]{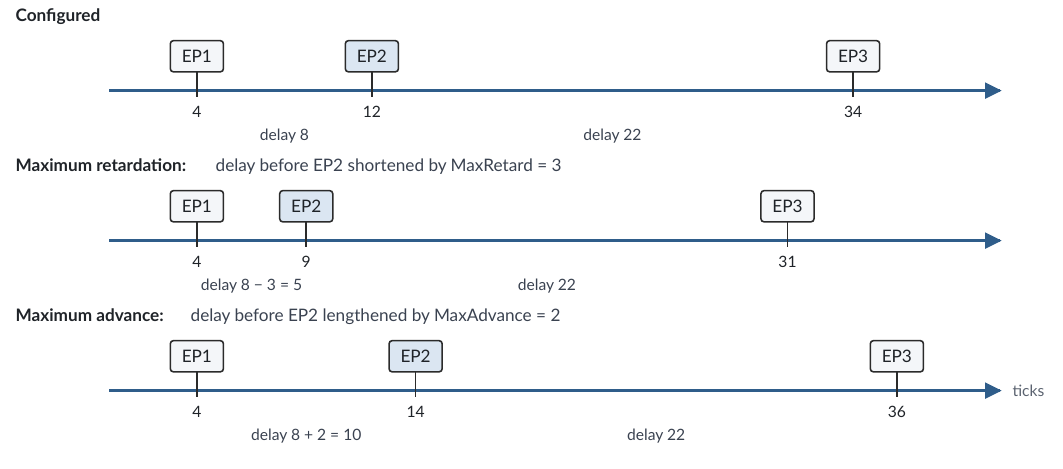}
\caption{Correction of a deviation at an adjustable expiry point (EP2, MaxRetard 3 ticks, MaxAdvance 2 ticks, example from~\cite{thesis}). Later expiry points move with EP2 and the delays after it stay unchanged.}
\label{fig:sync}
\end{figure*}

With explicit synchronisation, a local counter drives the table, while a separate synchronisation counter, which is not an operating system object, represents the global time. This is typical for a global time that is broadcast periodically over a network~\cite{autosaros}. The duration of the table must equal the range of the synchronisation counter, and both counters must have the same tick resolution. The application reports the current value of the synchronisation counter with \code{SyncScheduleTable(ST, Value)}. The operating system computes the deviation between the table and the global time and corrects it step by step at adjustable expiry points (Figure~\ref{fig:sync}). Each such expiry point carries two limits. MaxRetard is the largest number of ticks that may be subtracted from the delay before it, and MaxAdvance the largest number that may be added. Depending on the direction of the deviation, the operating system shortens the delay by at most MaxRetard or lengthens it by at most MaxAdvance. Expiry points keep their order. While the deviation stays within a configured precision, the table is in the state \emph{running and synchronous}.

\code{StartScheduleTableSynchron(ST)} starts a table at the zero point of the synchronisation counter. The value of that counter must first be known, and until the zero point is reached, the table waits in the state \emph{waiting}. \code{SetScheduleTableAsync(ST)} ends the synchronisation, and the table continues as an unsynchronised table.

\subsection{Interface}

Table~\ref{tab:api} lists the services for Schedule Tables and counters. All services return \code{E\_OK} on success. Error codes include \code{E\_OS\_ID} for an invalid identifier, \code{E\_OS\_VALUE} for an invalid tick value, \code{E\_OS\_STATE} when the table is in a state that does not allow the call, and \code{E\_OS\_NOFUNC} when the call has no effect, for example when a stopped table is stopped again.

\begin{table*}[t]
\centering
\caption{Services for Schedule Tables and counters in AUTOSAR OS~\cite{autosaros}.}
\label{tab:api}
\small
\begin{tabularx}{\textwidth}{@{}lL@{}}
\toprule
Service & Effect \\
\midrule
\code{StartScheduleTableRel(ST, Offset)} & start \code{Offset} ticks after the current counter value \\
\code{StartScheduleTableAbs(ST, Start)} & start when the counter reaches \code{Start} \\
\code{StopScheduleTable(ST)} & stop the table at once \\
\code{NextScheduleTable(From, To)} & start \code{To} when \code{From} reaches the end of its duration \\
\code{StartScheduleTableSynchron(ST)} & start at the zero point of the synchronisation counter \\
\code{SyncScheduleTable(ST, Value)} & report the current value of the synchronisation counter \\
\code{SetScheduleTableAsync(ST)} & end the synchronisation \\
\code{GetScheduleTableStatus(ST, Status)} & read the state of the table \\
\code{IncrementCounter(C)} & increment a software counter \\
\code{GetCounterValue(C, Value)} & read the current counter value \\
\code{GetElapsedValue(C, Value, Elapsed)} & ticks elapsed since a previously read value \\
\bottomrule
\end{tabularx}
\end{table*}

\section{Design and Implementation in DOSEK}\label{sec:design}

\subsection{DOSEK and the target system}

DOSEK was developed in several student projects at Hochschule Esslingen as an open alternative to commercial OSEK implementations, with documentation suited to teaching~\cite{dosek}. The target was a 16-bit Freescale HCS12 microcontroller (MC9S12DP256B on a Dragon12 evaluation board). A hardware timer raises an interrupt every 10\,ms and drives the system counter, so one counter tick corresponds to 10\,ms. Hardware-specific code is kept in a few files (Section~\ref{sec:files}).

DOSEK describes a task with a task control block (TCB) for its static data and an activation control block (ACB) for the data of each activation, such as state and stack, so that a task can be activated several times. As in OSEK OS, ready tasks are kept in one FIFO queue per priority. To find the highest ready priority in constant time, DOSEK uses the method described by Labrosse~\cite{labrosse}. The 64 priorities are mapped to an $8 \times 8$ ready table, and one additional byte marks the groups that contain a ready task, so that the highest ready priority is found with two table lookups.

\subsection{Integration principle}

\begin{figure*}[t]
\centering
\includegraphics[width=0.94\textwidth]{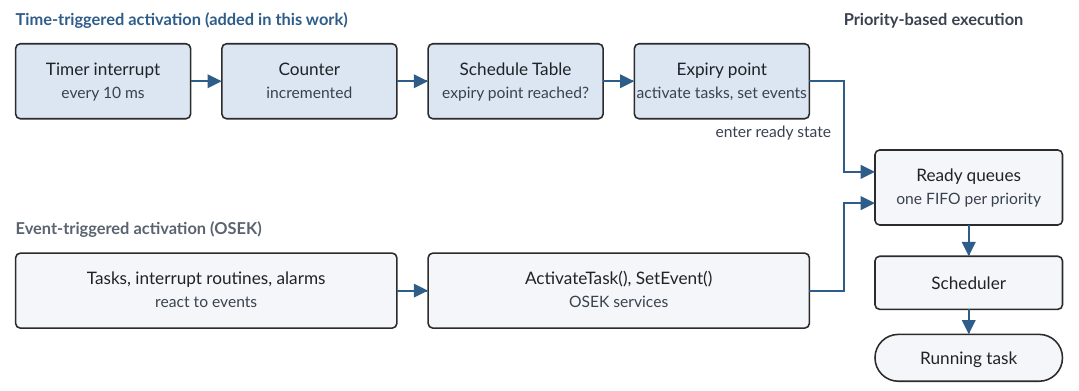}
\caption{Schedule Tables in DOSEK. Tasks activated by expiry points enter the same ready queues as tasks activated by other tasks or interrupts. Execution stays priority-based.}
\label{fig:integration}
\end{figure*}

Schedule Tables add a second way to activate tasks but do not change how ready tasks are scheduled (Figure~\ref{fig:integration}). On every timer tick the counter is incremented and the operating system processes the running Schedule Table. When an expiry point is reached, its tasks become ready and its events are set, just as with \code{ActivateTask()} and \code{SetEvent()}. The activated tasks enter the priority queues like any other ready task, and the scheduler decides when they run. Activation times are therefore fixed by the table, while execution still depends on priorities. This is the behaviour that AUTOSAR OS specifies, and it differs from OSEKtime, where the dispatcher starts each task exactly at its planned time.

\subsection{Data structures}

\begin{figure*}[t]
\centering
\includegraphics[width=0.72\textwidth]{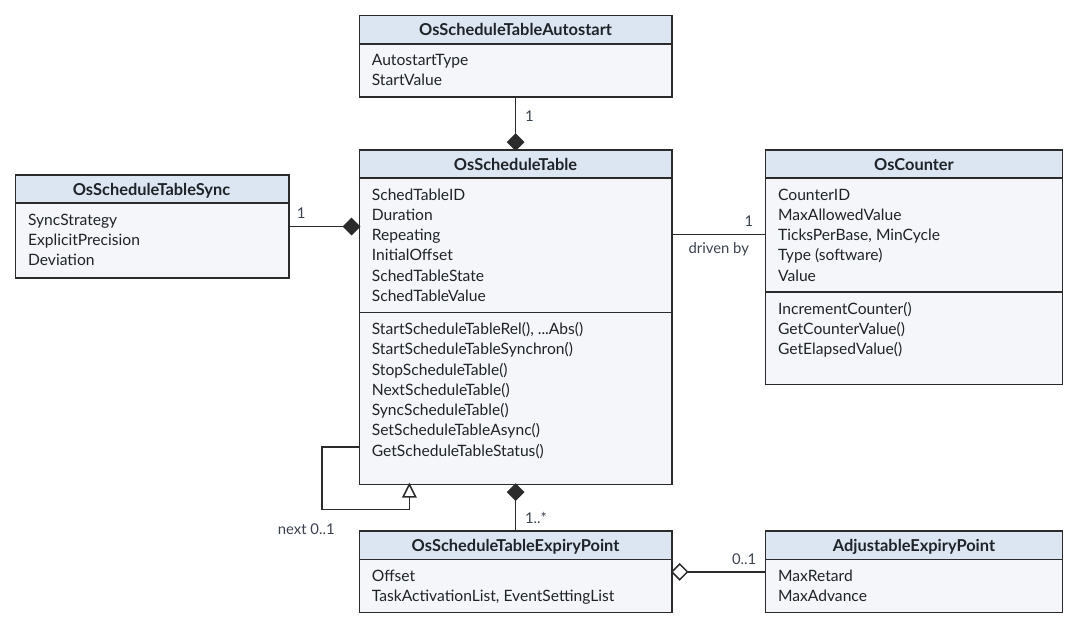}
\caption{Data structures for Schedule Tables in DOSEK (simplified class diagram). Filled diamonds mark parts that exist only together with their table.}
\label{fig:classes}
\end{figure*}

Figure~\ref{fig:classes} shows the data structures. \code{OsScheduleTable} holds the identifier, duration, repetition flag, initial offset, state and current position of a table, and references exactly one \code{OsCounter}. A table owns one or more expiry points, an autostart record with start type and start value, and a synchronisation record with strategy, precision and current deviation. A reference to another table implements \code{NextScheduleTable()}. \code{OsScheduleTableExpiryPoint} holds the offset and two linked lists, one for task activations and one for event settings. Expiry points that may be adjusted during explicit synchronisation have an additional record with MaxRetard and MaxAdvance. The expiry points of a table are also kept in a linked list, sorted by offset at configuration time, so that at run time the operating system only has to compare the table position with the offset of the next expiry point. \code{OsCounter} was reused from the earlier DOSEK version~\cite{dosek} and extended with the AUTOSAR counter interface.

\subsection{Configuration and file structure}\label{sec:files}

Like OSEK OS, DOSEK is configured statically. In this work the configuration is written by hand as preprocessor definitions in \code{config.h}, and \code{config.c} allocates the objects (Listing~\ref{lst:config}). An initialisation function \code{InitScheduleTables()} fills the table and expiry point structures from these definitions, builds the lists of expiry points and actions, and creates an activation control block with its own stack for every task that a table activates. A generator that writes these files from an XML description, as AUTOSAR intends, was left for future work.

\par\noindent\begin{minipage}{\linewidth}
\begin{lstlisting}[language=C,caption={Configuration of a single-shot Schedule Table, started at counter value 256 (excerpt from \code{config.h}, simplified). EP1 activates TASK1 and TASK3 and sets EVENT1 for TASK1. EP2 activates TASK2. Counters are configured in the same way.},label={lst:config}]
#define SCHEDTBL1                   0
#define SCHEDTBL1_COUNTER           CTR1_ID
#define SCHEDTBL1_REPEATING         FALSE
#define SCHEDTBL1_NEXT              SCHEDTBL_NEXT_NONE
#define SCHEDTBL1_DURATION          1024
#define SCHEDTBL1_AUTOSTART         ABSOLUTE
#define SCHEDTBL1_AUTOSTART_VALUE   256
#define SCHEDTBL1_SYNC              NONE

#define EP1_OFFSET                  512
#define EP1_TASKACTIVATION1         TASK1
#define EP1_TASKACTIVATION2         TASK3
#define EP1_EVENTSETTING1_EVENT     EVENT1_MASK
#define EP1_EVENTSETTING1_TASK      TASK1

#define EP2_OFFSET                  700
#define EP2_TASKACTIVATION1         TASK2
\end{lstlisting}
\end{minipage}\par

The file structure of DOSEK was replaced with the one AUTOSAR uses for basic software. \code{Compiler.h} holds compiler-specific definitions such as the interrupt syntax, \code{Platform\_Types.h} the processor-specific types, \code{Std\_Types.h} the standard return values such as \code{E\_OK}, and \code{Os.h} the data types of tasks, Schedule Tables and counters. Each operating system module has its own header and source file. The aim is that a port to another microcontroller or compiler only touches the compiler- and hardware-specific files, such as \code{Compiler.h} and \code{Platform\_Types.h}.

\subsection{Processing at run time}

Listing~\ref{lst:runtime} summarises the processing on each timer tick. It runs in the timer interrupt and is skipped if no Schedule Table is configured.

\par\noindent\begin{minipage}{\linewidth}
\begin{lstlisting}[caption={Processing of a Schedule Table on each timer tick.},label={lst:runtime}]
on timer interrupt (every 10 ms):
    if no Schedule Table is configured: return
    increment the counter
    st := the Schedule Table in use
    if st is STOPPED: return
    if st waits for its start and counter = start value:
        st.state := RUNNING
    if st has reached its duration:
        stop st
        if a next table is set: start it
        else if st is repeating: restart st
    if the next expiry point is reached:
        activate its tasks
        set its events
        move to the following expiry point
\end{lstlisting}
\end{minipage}\par

\section{Validation}\label{sec:validation}

The implementation was tested on the HCS12 target with a set of test applications. Each test has its own configuration and a drawing of the expected timeline. The tests include the absolute start of a table, stopping a table from a task and chaining with \code{NextScheduleTable()}.

\begin{figure*}[t]
\centering
\includegraphics[width=0.94\textwidth]{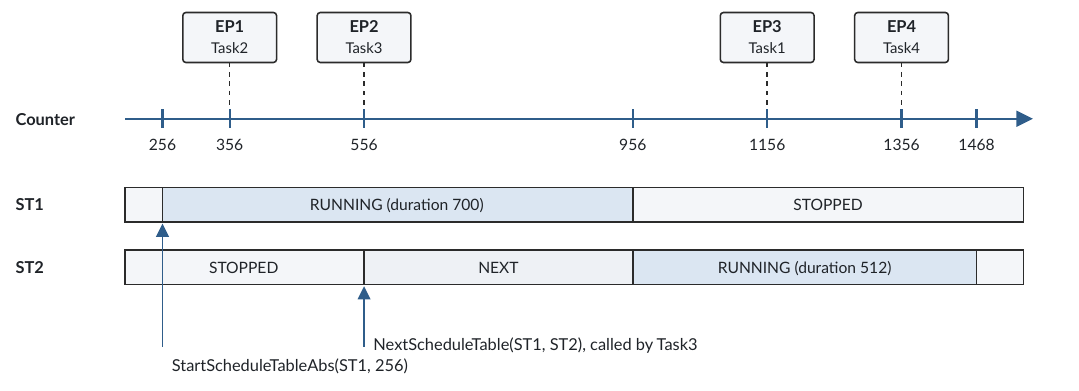}
\caption{Chaining test. ST1 (duration 700 ticks, expiry points at 100 and 300) is started at counter value 256. Task3 calls \code{NextScheduleTable(ST1, ST2)}, and ST2 (duration 512 ticks, expiry points at 200 and 400) starts when ST1 ends.}
\label{fig:chaining}
\end{figure*}

Figure~\ref{fig:chaining} shows the chaining test. ST1 is started at counter value 256, and its expiry points activate Task2 at 356 and Task3 at 556. Task3 calls \code{NextScheduleTable(ST1, ST2)}, so ST2 enters the state \emph{next}. When ST1 reaches the end of its duration at 956, ST2 starts, activates Task1 at 1156 and Task4 at 1356, and stops at 1468.

Explicit synchronisation is part of the design and the data structures but was not tested, because it needs a global time that other control units provide over a bus. The thesis reports no timing measurements, so the tests show that expiry points are processed at the configured counter values, but not how long the activated tasks wait before they run. The AUTOSAR conformance tests were not applied.

\section{Discussion}\label{sec:discussion}

\paragraph{Time-triggered activation in a priority-scheduled kernel.} A Schedule Table fixes when a task is activated, not when it runs. For tasks to run close to their activation times, time-triggered tasks need higher priorities than event-triggered tasks, and the designer has to make sure that each task completes before its next activation. With few tasks this can be checked by hand. With more tasks, schedule errors become likely, and a periodic task may be activated again before it has finished. OSEK OS rejects an activation beyond the number of activations configured for a task and returns \code{E\_OS\_LIMIT}~\cite{osekos}. DOSEK reached its limits in this case at the time and reinitialised the memory area of the task. In scalability classes 2 and 4, AUTOSAR OS adds timing protection, which bounds the execution time of each task and the time between its activations~\cite{autosaros}. It needs hardware support and was outside the scope of this work. In industrial practice, timing analysis tools are used to check task schedules.

\paragraph{Configuration.} Writing the configuration by hand is error-prone, because the same identifiers appear in several places and the expiry points have to be sorted by offset. A generator that reads an XML description and writes \code{config.h} and \code{config.c} would remove these sources of error. The OIL files of DOSEK were not extended for Schedule Tables, because a move to XML was expected.

\paragraph{Retrospective (2026).} Schedule Tables are still part of the operating system specification of the AUTOSAR Classic Platform~\cite{autosaros2411}. The explicit synchronisation that this work could not test is supported in AUTOSAR by the Synchronized Time-Base Manager, which provides global time bases to which Schedule Tables can be synchronised~\cite{stbm}. Open-source kernels also implement Schedule Tables (Section~\ref{sec:related}). The pattern itself, activation at fixed points of a timetable that is kept in step with a global time, remains relevant wherever distributed functions must act at agreed times.

\paragraph{Changes since release 4.0.} The Schedule Table part of the specification has changed little since release 4.0~\cite{autosaros}. All requirements of that release on Schedule Tables and their synchronisation still exist in release R24-11 under the same numbers, and the services keep their signatures~\cite{autosaros2411}. Four changes concern this work. First, the operating system now only has to process the activation of a task at an expiry point before it sets events of the same task, and no further assumptions about the order may be made. The order implemented in DOSEK, all activations before all event settings, still meets this rule. Second, MaxRetard and MaxAdvance are now called MaxShorten and MaxLengthen. The rules that apply them state that a table that is behind the synchronisation counter shortens the next delay and a table that is ahead lengthens it. In release 4.0, the text of these two rules stated the opposite, while the example figure of the same specification already showed this behaviour. Third, the rules for Schedule Tables on multi-core systems, which release 4.0 published in a separate specification~\cite{mcos}, have been part of the operating system specification since release 4.0.3 (2011). A table is processed on the core of its OS-Application and can activate tasks and set events on other cores. Fourth, the global time to which tables are synchronised can now also come from Ethernet. The Synchronized Time-Base Manager was already part of release 4.0~\cite{stbm40}, and time synchronisation over Ethernet was added in release 4.2.1 (2014)~\cite{ethtsyn}.

\paragraph{Next steps on current hardware.} Several of the open points can be taken further on current hardware. Many automotive microcontrollers today are 32-bit devices with several cores, and Schedule Tables on different cores can be kept in step through synchronised counters~\cite{autosaros2411}. An implementation on such a device could use a free-running hardware timer as the counter, with a finer resolution than the 10\,ms tick used here. These microcontrollers often also provide a memory protection unit and timer hardware for monitoring execution times, which AUTOSAR OS names as the preconditions for memory and timing protection~\cite{autosaros2411}. On such hardware, the protection features left out in 2010 would be feasible. Explicit synchronisation could be tested against the global time of an Automotive Ethernet network, which AUTOSAR distributes with time synchronisation based on IEEE 802.1AS~\cite{ethtsyn}. A simulation of the kernel on a host computer, as Trampoline offers with its POSIX target~\cite{trampoline}, would let the test applications run automatically and without target hardware.

\paragraph{Further ideas.} The expiry points of a table are sorted by offset, so the next expiry point is always known. An implementation could therefore program a hardware timer to that point instead of taking an interrupt on every tick, which would reduce the interrupt load. The open question of Section~\ref{sec:validation}, how long an activated task waits before it runs, could be answered with the AUTOSAR Run-Time Interface (ARTI), whose trace hooks mark both the activation and the start of a task~\cite{autosaros2411}. Schedule Tables could also be derived from timing requirements instead of being written by hand, by a generator that checks the resulting schedule with the timing analysis methods that AUTOSAR describes~\cite{autosartiming}. With a common global time, the expiry points on several control units could be aligned with the time-triggered transmission windows of IEEE 802.1Qbv in a time-sensitive network~\cite{tsn}, so that a sensor task, its message and the receiving task follow one timetable. For teaching, a host simulation that shows the timetable, the ready queues and the running task side by side would make the difference between activation and execution visible.

\section{Conclusion}\label{sec:conclusion}

This work added AUTOSAR OS Schedule Tables and the counter interface to DOSEK, an event-triggered, OSEK-compatible teaching operating system. Tasks can now be activated from statically configured timetables, once or periodically, and tables can be chained. Synchronisation to a global time is part of the design. Execution remains under the control of the existing priority-based scheduler. An AUTOSAR-conformant file structure prepares the system for further ports. Test applications on an HCS12 microcontroller showed the expected behaviour for starting, stopping and chaining. The next steps identified at the time were memory and timing protection, tests of explicit synchronisation in a distributed setup, a simulation of the whole system on a host computer and a generator that writes the configuration from XML. Section~\ref{sec:discussion} outlines how they could be approached on current hardware and adds further ideas.

\section*{Acknowledgements}

The author thanks Prof.~Dr.~Jörg Friedrich, who initiated DOSEK and supervised the thesis, Dionysios Satikidis for supporting the work at Hochschule Esslingen, and Prof.~Dr.~Nikolaus Kappen, the second examiner.

\end{document}